\documentclass[10pt,twocolumn]{article}
\pdfoutput=1
\usepackage[T1]{fontenc}
\usepackage[english]{babel}
\usepackage{amsmath,amsthm}
\usepackage{graphicx}
\usepackage{siunitx}
\usepackage{dsfont}
\usepackage[numbers,sort&compress]{natbib}
\usepackage{clockpaper}
\usepackage{bm}
\usepackage[colorlinks=true]{hyperref}
\newtheorem{theorem}{Theorem} \newtheorem{proposition}{Proposition}
\newcommand{\tres}{\bar\tau_{\mathrm{res}}}
\newcommand{\E}{\mathbb{E}}
\newcommand{\tr}{\operatorname{tr}}
\newcommand{\Var}{\operatorname{Var}}
\newcommand{\cL}{\mathcal{L}}
\newcommand{\openone}{\mathds{1}}
\ifdefined\locked\else\newenvironment{locked}{}{}\fi

\begin{document}

\title{Precision of Clocks That Tick by Emitting Quanta}

\author{Rohit Narula}
\email{rnarula@physics.iitd.ac.in}
\affiliation{Department of Physics, Indian Institute of Technology Delhi, Hauz Khas, New Delhi 110016, India}

\maketitle

\begin{abstract}
Quantum clocks can tick more regularly than any classical clock, and the advantage is usually traced to coherence created by a Hamiltonian. Classical clocks that record every jump obey the clock uncertainty relation $S\tres\le1$, where $S$ is the precision of the best linear estimate of the elapsed time from the counted ticks and $\tres$ the mean wait for the next tick seen from a random instant. We show that a clock whose state only decays between ticks can beat this bound without a Hamiltonian because interference between decay paths that end at one detector suppresses early ticks. Two levels already reach $S\tres=4/3$ and we prove that no such clock with a finite number of levels reaches two when every jump is recorded. The reason is that a fixed part of the wait is hidden from every estimate that the ticks allow. For the best clock with $d$ levels the gap to two closes like $(\ln d)^2/d^2$. If every jump is recorded, $S\tres>2$ therefore certifies that a Hamiltonian acts between the recorded jumps. A driven emitter can exceed two or fall below the classical bound with the same dynamics depending only on which jumps are recorded.
\end{abstract}

\section{Introduction}
\label{sec:intro}

Many clocks tick at random, like a detector that clicks whenever a photon arrives, and an observer who counts the ticks can estimate how much time has passed. The precision $S$ of the best estimate is the inverse of its variance per unit time. The mean residual time $\tres$ is the average wait until the next tick for an observer who starts watching at a random instant. Long gaps between ticks cover more of the time line than short ones, and $\tres$ therefore grows with the spread of the waits as well as with their mean. For classical clocks whose jumps are all counted, Prech et al.\ proved the clock uncertainty relation $S\tres\le1$~\cite{prech2025optimal}. A Poisson clock, which ticks at a constant rate whatever its past, has $S\tres=1$. The averaging time needed for a given relative error is inversely proportional to $S$, which makes $S\tres$ the factor by which a clock shortens the averaging time of a Poisson clock of equal $\tres$.

Quantum clocks can do better, and the usual reason is a Hamiltonian. Known quantum violations of the kinetic uncertainty relation, which caps the precision of counting by the mean rate of jumps~\cite{garrahan2017simple,diterlizzi2019kinetic}, rest on coherence between energy eigenstates, measured by the commutator $[H,\rho_{\mathrm{ss}}]$ of the Hamiltonian with the steady state~\cite{prech2025role}. Similar coherence terms enter other quantum bounds~\cite{hasegawa2020quantum,vanvu2022thermodynamics,nishiyama2024exact,vanvu2025fundamental,singh2026quantum}, and coherence of this kind lets quantum clocks beat classical clocks of equal size~\cite{woods2022quantum,olamaei2026least}. A separate family of bounds limits the regularity of clocks by the entropy they produce~\cite{barato2015thermodynamic,gingrich2016dissipation,erker2017autonomous,pearson2021measuring,schwarzhans2021autonomous}. At $H=0$ the commutator vanishes and the kinetic bound returns to its classical form~\cite{prech2025role}. The clock uncertainty relation is tighter than the kinetic one~\cite{prech2025optimal}, and a clock can therefore violate it and still obey the kinetic bound.

Interference between decay paths survives at $H=0$. When several excited levels decay to one final state and their photons reach one detector, the emission amplitudes add and can interfere. The vacuum generates this interference~\cite{agarwal2000anisotropic,heeg2013vacuum}, which can cancel spontaneous emission~\cite{zhu1996spectral}, narrow resonance fluorescence~\cite{zhou1996ultranarrow} and modify the spin beats of charged quantum dots~\cite{dutt2005stimulated}. Dost and Woods proposed a clock that ticks by the emission of close-lying levels~\cite{dost2023quantum}, whose splitting is a Hamiltonian. Two earlier results bear on clocks at $H=0$. For semi-Markov records in general, the clock uncertainty relation no longer holds once the conditional waits are sub-Poissonian on average~\cite{macieszczak2024ultimate}. When every jump operator changes the energy by a fixed amount, relations of the thermodynamic and kinetic type keep their classical form~\cite{nishiyama2025quantum}. Neither result says how far interference between decay paths can lift $S\tres$ above one. We answer this question and show what a larger measured value says about the clock.

We find that a Hamiltonian-free clock can beat every classical clock that records every jump, by a factor that approaches two and never reaches it (Theorems~\ref{thm:main} and~\ref{thm:gap}). The gain comes from interference that makes early ticks rarer. A clock with two levels attains $S\tres=4/3$ (Theorem~\ref{thm:d2}) and one with three attains $1.516$ (Theorem~\ref{thm:m3}). Between ticks a Hamiltonian-free clock decays and does nothing else, and this fixes the cap. The amplitude for a tick a time $t$ after the last one is a sum of decaying exponentials, and so are the estimates allowed by the labels, which say which detector ticked. One combination of $t$ and $t^2$ times this amplitude is orthogonal to every such estimate and yet overlaps the wait, and the part of the wait along it stays unknown to the observer. That part is half the smallest error of a classical clock. A Hamiltonian rotates the state between ticks and lifts this restriction.

\begin{figure*}[t]
\includegraphics[width=\textwidth]{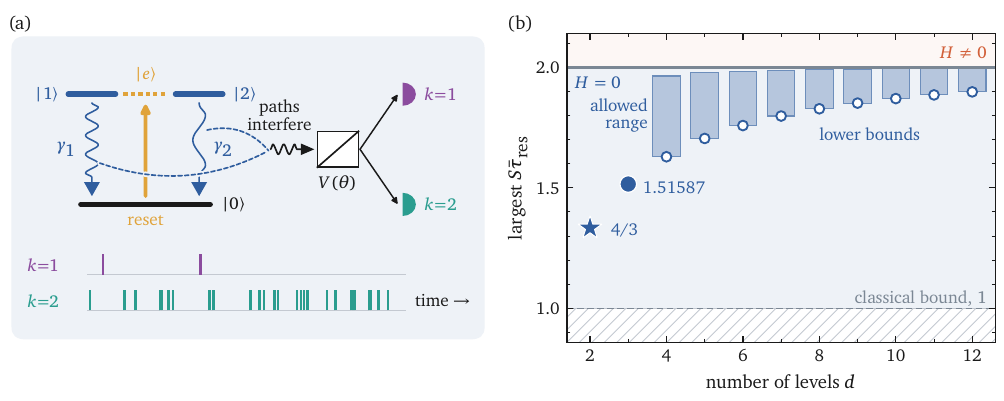} \caption{\textbf{A clock whose two decay paths meet at one detector.} (a) Two degenerate levels (blue) decay at the rates $\gamma_1$ and $\gamma_2$ to $|0\rangle$, and an instantaneous reset (gold) returns the clock to their superposition $|e\rangle$. Decay and reset are one jump and one tick. A polarizer $V(\theta)$ sends the photon of either path (dashed) to both detectors, whose clicks carry the labels $k=1$ (purple) and $k=2$ (teal). Below, a simulated record of the optimal clock of Sec.~\ref{sec:twolevel}. (b) Largest $S\tres$ against the number of levels $d$. Classical clocks stay in the hatched region, Hamiltonian-free clocks in the blue band below two, and values in the red region need $H\neq0$. The star is the two-level optimum $4/3$, the filled circle the three-level optimum of Theorem~\ref{thm:m3}, and the open circles are lower bounds from the clocks of Appendix~\ref{app:table}. The blue bars show the range between these and the upper bound of Eq.~\eqref{eq:gap-small}.}
\label{fig:clock}
\end{figure*}

These results follow from a bound on the best estimator linear in the label counts, the numbers of ticks seen by each detector. It obeys $S\le1/(\tres-\delta)$, where $\delta$ measures how far the steady state is from commuting with the decay rates (Theorem~\ref{thm:qcur}). Reading the order of the labels leaves the factor of two in place over long observations (Theorem~\ref{thm:fullrecord}). The largest value $M(d)$ over clocks with $d$ levels approaches two with a gap that shrinks as $(\ln d)^2/d^2$ [Theorem~\ref{thm:gap} and Fig.~\ref{fig:clock}(b)]. Appendix~\ref{app:imperfect} treats missed ticks and reset pulses of finite duration. All results assume a finite dimension, a unique steady state and a nonzero tick rate, and all but those on missed ticks assume that every jump is recorded.

A measured value above two therefore certifies that a Hamiltonian acts between the recorded jumps, provided that every decay channel is monitored. The proviso matters, since a classical cascade whose inner transitions go unseen can also pass two (Sec.~\ref{sec:record}). The certificate is a statement about the record, because the same master equation can be written with other jump operators and another Hamiltonian.

\section{A clock and its record}
\label{sec:setup}

In the clock of Fig.~\ref{fig:clock}(a) two degenerate levels $|1\rangle$ and $|2\rangle$ decay at the rates $\gamma_1$ and $\gamma_2$ to a level $|0\rangle$, each decay emitting one photon, and the clock returns at once to the superposition $|e\rangle$ of the decaying levels, with weights $x_1$ and $x_2=1-x_1$. An instantaneous reset can be folded into the jump operator, which then carries the clock straight from a decaying level to $|e\rangle$. The photon and the return are one tick, and the dimension $d$ counts the decaying levels, which hold all the population, here $d=2$. Section~\ref{sec:record} treats resets by a pulse of finite duration. The observer holds the labels of the ticks in their order but lacks their times, with which reading the elapsed time would be trivial.

A general clock of this kind is a Markovian open quantum system~\cite{lindblad1976generators,gorini1976completely} whose density matrix $\rho$ changes through quantum jumps $L_k$ only,
\begin{equation}
\frac{d\rho}{dt}=-\frac12\{\Gamma,\rho\}+\sum_kL_k\rho L_k^\dagger,\qquad \Gamma=\sum_kL_k^\dagger L_k .
\label{eq:lindblad}
\end{equation}
Each jump operator $L_k$ is one way to emit a quantum, and the decay operator $\Gamma$ collects their rates~\cite{plenio1998quantum,wiseman2009quantum}. Every jump is recorded as a tick with a label, and a label may group several jump operators that the detector lumps together. Between ticks the state follows the no-jump evolution $e^{-\Gamma t/2}$~\cite{carmichael1989photoelectron}, which damps its components without rotating them.

A linear estimate of the elapsed time gives each tick of label $k$ a weight $w_k$. Over a long observation it grows at the rate $\bm w\cdot\bm J$, with $\bm J$ the mean tick rates, and its variance grows at the rate $\bm w^{\top}\mathsf D\,\bm w$, with $\mathsf D$ the long-time covariance rates of the counts. The best weights give the precision~\cite{prech2025optimal}
\begin{equation}
S=\max_{\bm w}\frac{(\bm w\cdot\bm J)^2}{\bm w^{\top}\mathsf D\,\bm w}=\bm J^{\top}\mathsf D^{+}\bm J,
\label{eq:S}
\end{equation}
with $\mathsf D^+$ the pseudo-inverse of $\mathsf D$. Every jump is a tick, hence the mean residual time is $\tres=\tr(\Gamma^{-1}\rho_{\mathrm{ss}})$, with $\rho_{\mathrm{ss}}$ the steady state. The mean tick rate is the dynamical activity $\mathcal A=\tr(\Gamma\rho_{\mathrm{ss}})$.

Clocks that reset to one state are the building blocks of the argument. Their jump operators are $L_k=|e\rangle\langle\phi_k|$ with $\sum_k|\phi_k\rangle\langle\phi_k|=\Gamma$, and every tick returns them to one pure state $|e\rangle$, as in the single-reset systems of Refs.~\cite{brandes2008waiting,ptaszyski2018first}. Writing $\langle\phi_k|=\langle v_k|\Gamma^{1/2}$, the rows $\langle v_k|$ form an isometry $V$, $V^\dagger V=\openone$. This $V$ is the detection basis, the lossless optics that routes the decay paths to the detectors, such as the polarizer of Fig.~\ref{fig:clock}(a), and all detection bases share one $\Gamma$. Each detector sees all decay paths at once, and their amplitudes interfere. The joint density of the waiting time $t$ and the label $k$ is
\begin{equation}
p_k(t)=|\langle v_k|u(t)\rangle|^2,\qquad u(t)=e^{-\Gamma t/2}\,\Gamma^{1/2}|e\rangle,
\label{eq:pk}
\end{equation}
with $\int_0^\infty\|u\|^2dt=1$. In the eigenbasis $|j\rangle$ of $\Gamma$, with rates $\gamma_j$ and reset weights $x_j=|\langle j|e\rangle|^2$, the cross terms of $p_k(t)$ carry the interference and can be negative.

\begin{figure*}[t]
\includegraphics[width=\textwidth]{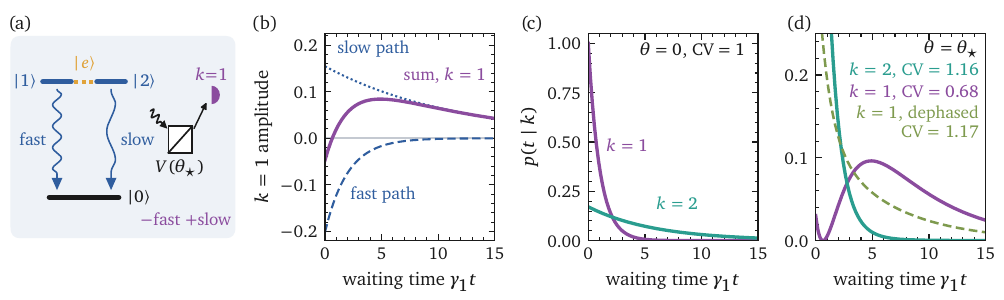} \caption{\textbf{How two decay paths make one label regular.} The optimal two-level clock, with time in units of $1/\gamma_1$. (a) The reset state decays along a fast and a slow path, whose amplitudes meet at the detector of label $k=1$ with opposite signs. (b) The two contributions to the amplitude $\langle v_1|u(t)\rangle$ of Eq.~\eqref{eq:pk} (blue) and their sum (purple), which passes through zero. (c),(d) Waiting-time densities $p(t|k)$ of the labels $k=1$ (purple) and $k=2$ (teal), each normalized to one, with their coefficients of variation CV, the standard deviation of the wait over its mean. (c) At $\theta=0$ both are exponential. (d) At $\theta_\star$, on an expanded scale, the label $k=1$ has $\mathrm{CV}<1$. With the reset dephased (green, dashed) its density decays from its largest value at $t=0$.}
\label{fig:mech}
\end{figure*}

The waits of such a clock are independent and identically distributed, and its precision follows from the moments of one wait, a special case of the best counting estimate for semi-Markov records~\cite{macieszczak2024ultimate,carollo2019unraveling}. The best estimate credits each tick with the mean wait $\E[t|k]$ of its label. Its variance grows by $\E[\Var(t|k)]$ per tick while the elapsed time grows by $\E[t]$, which gives $S=\E[t]/\E[\Var(t|k)]$, and a random instant tends to fall in a long wait, which gives $\tres=\E[t^2]/(2\E[t])$. Hence (Appendix~\ref{app:relation})
\begin{equation}
S\tres=\frac{\E[t^2]}{2\,\E\big[\Var(t\,|\,k)\big]} .
\label{eq:reduced}
\end{equation}

In a classical clock that records every transition, each state is left at a fixed rate, and the wait is exponential given the state. A label leaves open which state the reset chose, and every conditional density is therefore a mixture of exponentials. An exponential has a variance of half its second moment, mixing can only spread the waits further, and Eq.~\eqref{eq:reduced} gives $S\tres\le1$. A quantum clock beats this bound when its labels pin down the waits more sharply than any mixture of exponentials, which the negative interference terms of $p_k(t)$ allow.

\section{Two decay paths}
\label{sec:twolevel}

In the two-level clock of Fig.~\ref{fig:clock}(a) the two paths can nearly cancel at one detector during the first stretch after each tick. At a polarizer angle $\theta$ the amplitude that reaches the detector of label $k=1$ is $\cos\theta\,a_1e^{-\gamma_1t/2}+\sin\theta\,a_2e^{-\gamma_2t/2}$, where $a_j=\sqrt{\gamma_jx_j}$. When the two terms have opposite sign, the density $p_1(t)$ rises from near zero before it decays [Fig.~\ref{fig:mech}(b,d)]. Early ticks of that label are suppressed, and its waits spread less about their mean than those of any mixture of exponentials.

\begin{figure}[t]
\includegraphics[width=\columnwidth]{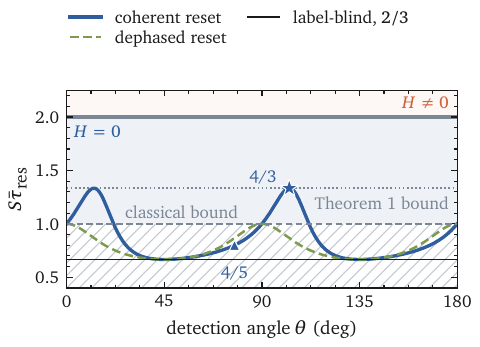} \caption{\textbf{One master equation, many records.} $S\tres$ of the optimal two-level clock against the detection angle $\theta$, for the coherent reset (blue), for the reset dephased between the decay modes (green, dashed), and for ticks counted blind to their labels (black). The dotted line at $4/3$ is the bound of Theorem~\ref{thm:qcur}, which holds at every angle. The star marks $4/3$ at $\theta_\star=\ang{102.6}$ and the triangle $4/5$ at $\pi-\theta_\star$, where the interference has the wrong sign. Shading as in Fig.~\ref{fig:clock}(b).}
\label{fig:theta}
\end{figure}

One closed form shows how the precision depends on the detection basis. Let a row of the basis be $(\cos\theta,e^{i\varphi}\sin\theta)$. At the rate ratio $\gamma_2/\gamma_1=3-2\sqrt2$ and the reset weight $x_1=(2+\sqrt2)/4$ (Appendix~\ref{app:relation})
\begin{equation}
S\tres=\Big[\frac32-\frac{\cos^22\theta}{4-(\sqrt2\cos2\theta+\sin2\theta\cos\varphi)^2}\Big]^{-1}.
\label{eq:D-Stheta}
\end{equation}
At $\theta=0$ each detector sees one path and $S\tres=1$. At $\varphi=0$ and $\theta_\star=\ang{102.6}$, with $\tan\theta_\star=-\sqrt{10+3\sqrt{11}}$, the two paths reach the first detector with opposite signs and $S\tres=\frac43$. At $\pi-\theta_\star$ they arrive with equal signs, early ticks are enhanced, and $S\tres=\frac45$. A quarter-cycle phase $\varphi=\pi/2$, or a reset to the mixture of $|1\rangle$ and $|2\rangle$ in place of their superposition, removes the interference and the gain with it.

The rare label $k=1$ improves the whole estimate by marking the long waits. In the optimal clock it ends $\qty{7.4}{\percent}$ of the waits, which are about eight times longer on average than the others and have a coefficient of variation of $0.68$. Counting ticks without their labels gives $S\tres=2/3$. The labels remove the spread between long and short waits, half the scatter in this clock, and double this value to $4/3$.

As the polarizer turns, $S\tres$ moves from below the classical bound up to $4/3$ (Fig.~\ref{fig:theta}), while the master equation, its steady state and $\tres$ stay fixed. For a clock that resets to one state, the jump term of Eq.~\eqref{eq:lindblad} is $|e\rangle\langle e|\tr(\Gamma\rho)$ for every $V$. The gain therefore belongs to the record.

A bound on every Hamiltonian-free clock explains why two levels stop at $4/3$. It is the clock uncertainty relation with $\tres$ lowered by a quantum correction $\delta$.

\begin{locked}\begin{theorem}[Clock uncertainty relation without a Hamiltonian]
Let a clock on a Hilbert space of finite dimension $d$ obey Eq.~\eqref{eq:lindblad}, with jump operators of any rank grouped into any number of labels, every jump recorded, a unique steady state $\rho_{\mathrm{ss}}$ and a nonzero tick rate. Then the precision of the best estimator linear in the tick counts obeys
\begin{equation}
\begin{gathered}S\le\frac{1}{\tres-\delta},\\ \delta=\min_Y\big\|\Gamma^{1/2}Y(\rho_{\mathrm{ss}}^+)^{1/2}-\Gamma^{-1/2}\rho_{\mathrm{ss}}^{1/2}\big\|_2^2,\end{gathered}
\label{eq:qcur}
\end{equation}
where $Y$ runs over Hermitian operators supported on the range of $\rho_{\mathrm{ss}}$. The correction $\delta$ is nonnegative and vanishes if and only if $[\Gamma,\rho_{\mathrm{ss}}]=0$, and the bound obeys $1/\tres\le1/(\tres-\delta)\le\mathcal A$.
\label{thm:qcur}
\end{theorem}\end{locked}

Here $\rho_{\mathrm{ss}}^+$ is the pseudo-inverse of $\rho_{\mathrm{ss}}$ and $\|\cdot\|_2$ the Frobenius norm. The proof (Appendix~\ref{app:relation}) is one Cauchy--Schwarz inequality between the fluctuations of the counts and a trial operator $Y$, a guess for the time that each tick stands for. It bounds $S$ by a functional $\Phi_\Gamma$ of the steady state,
\begin{equation}
\begin{gathered}S\le\frac{1}{\Phi_\Gamma(\rho_{\mathrm{ss}})}=\frac1{\tres-\delta},\\ \Phi_\Gamma(\rho)=\sup_Y\big[2\tr Y-\tr(\rho^+Y\Gamma Y)\big].\end{gathered}
\label{eq:phi}
\end{equation}
The ideal guess $\Gamma^{-1}\rho_{\mathrm{ss}}$ would return the classical bound. It is admissible when it is Hermitian, that is, when $\Gamma$ and $\rho_{\mathrm{ss}}$ commute. Otherwise $\delta$ is its distance from the nearest Hermitian guess, a measure of noncommutation that plays the part of $[H,\rho_{\mathrm{ss}}]$ in the kinetic bound. A Hamiltonian or an unrecorded jump would add a term to the identity behind the proof. All detection bases share one $\Gamma$ and hence one bound, while $S$ varies between them, and the bound can be tight in the best basis at most. A measured $S$ and $\tres$ give the lower bound $\delta\ge\tres-1/S$ on the coherence between decay paths.

In two levels the correction has a closed form. With $\gamma_1$ and $\gamma_2$ the eigenvalues of $\Gamma$, $p_1$ and $p_2$ the populations of $\rho_{\mathrm{ss}}$ in its eigenbasis and $\rho_{12}$ the coherence between them,
\begin{equation}
\delta=\frac{|\rho_{12}|^2(\gamma_1-\gamma_2)^2}{\gamma_1\gamma_2(\gamma_1p_1+\gamma_2p_2)} .
\label{eq:delta2}
\end{equation}
The average post-jump state $\sum_kL_k\rho_{\mathrm{ss}}L_k^\dagger=\frac12\{\Gamma,\rho_{\mathrm{ss}}\}$ is positive. This caps the coherence and gives $\delta\le\tres/4$.

\begin{locked}\begin{theorem}[Two levels]
Every two-level clock of Theorem~\ref{thm:qcur} obeys $S\tres\le\tres/(\tres-\delta)\le4/3$. The value $4/3$ is attained by the clock that resets to $|e\rangle$ with the rate ratio $\gamma_2/\gamma_1=3-2\sqrt2$ and the reset weight $x_1=(2+\sqrt2)/4$, read in the real detection basis rotated by $\theta_\star$. Every two-level clock with $S\tres=4/3$ resets to one state with these rates and this weight, up to a common scale of the rates and the order of the levels.
\label{thm:d2}
\end{theorem}\end{locked}

\section{Up to twice the classical precision}
\label{sec:factor2}

More levels give more paths to cancel, and the gain grows toward a factor of two. For a clock that resets to one state, a detection basis and the times assigned to its labels form one Hermitian operator, the time operator $\hat t$. Its eigenvectors are the detector modes and its eigenvalues the times that the labels stand for. With the moment matrices $A$ and $B$, the integrals of $uu^\dagger$ and of $t\,uu^\dagger$ over the wait, the least error is (Appendix~\ref{app:factortwo})
\begin{equation}
\begin{aligned}\min_V\E\big[\Var(t\,|\,k)\big]&=\min_{\hat t=\hat t^\dagger}\int_0^\infty\big\|(t-\hat t)u(t)\big\|^2dt\\&=\E[t^2]-\tr(\hat t_{\star} B),\end{aligned}
\label{eq:sld}
\end{equation}
where the minimizer $\hat t_{\star}$ solves $A\hat t+\hat tA=2B$ on the range of $A$. The largest $S\tres$ over detection bases is therefore
\begin{equation}
Q_{\max}(\Gamma,e)=\max_VS\tres=\frac{\E[t^2]}{2\,[\E[t^2]-\tr(\hat t_{\star} B)]},
\label{eq:qmax}
\end{equation}
and in this basis Theorem~\ref{thm:qcur} is tight (Appendix~\ref{app:factortwo}).

\begin{figure}[t]
\includegraphics[width=\columnwidth]{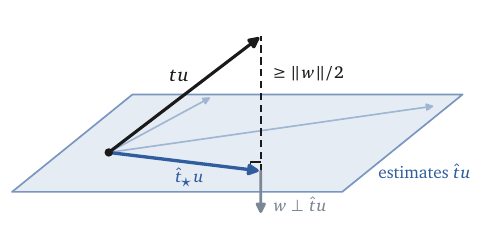} \caption{\textbf{The geometry of the factor two.} The estimates $\hat tu$ of all Hermitian time operators (blue plane) and the target $tu$, as vectors in time. The vector $w=(t-t^2\Gamma/2)u$ (grey) is orthogonal to every estimate and has overlap $-\|w\|^2/2$ with $tu$. The distance from $tu$ to the best estimate $\hat t_\star u$ (dashed) is therefore at least $\|w\|/2$, and every estimate errs by at least $\|w\|^2/4=\E[t^2]/4$.}
\label{fig:geom}
\end{figure}

The factor two comes from one vector orthogonal to every estimate (Fig.~\ref{fig:geom}). In the space of vector-valued functions of time with the real inner product $\mathrm{Re}\int_0^\infty\langle\cdot,\cdot\rangle dt$, each estimate is a vector $\hat tu$ and the clock aims at the vector $tu$. Since $u'=-\Gamma u/2$, the vector $w=(t-t^2\Gamma/2)u$ obeys $\frac{d}{dt}[t^2\langle u,\hat tu\rangle]=2\,\mathrm{Re}\langle w,\hat tu\rangle$. The left side integrates to zero, and $w$ is orthogonal to every estimate. It has squared norm $\E[t^2]$ and overlap $-\E[t^2]/2$ with $tu$. Completing the square gives, for every Hermitian $\hat t$,
\begin{equation}
\begin{aligned}\int_0^\infty\!\big\|(t-\hat t)u\big\|^2dt={}&\frac{\E[t^2]}{4}\\&+\int_0^\infty\!\Big\|\Big(\frac{3t}{2}-\frac{t^2\Gamma}{4}-\hat t\Big)u\Big\|^2dt .\end{aligned}
\label{eq:sos}
\end{equation}
The last integral is strictly positive, since $t^2e^{-\gamma_jt/2}$ is linearly independent of $te^{-\gamma_jt/2}$ and of all pure exponentials. Equation~\eqref{eq:reduced} then gives $S\tres<2$. With a Hamiltonian the clock also rotates between ticks. The vector $tu+t^2u'$ stays orthogonal to every estimate and keeps its overlap with $tu$, but its norm grows with the rotation of $u$, and the distance it guarantees shrinks.

The bound extends to clocks whose ticks lead to several states. The average post-jump state $\frac12\{\Gamma,\rho_{\mathrm{ss}}\}$ is positive, and its eigenvectors split the steady state into steady states of clocks that reset to one state with an unchanged $\Gamma$. The functional $\Phi_\Gamma$ is concave while $\tres$ is linear, and the bound $\tres/\Phi_\Gamma$ for the whole clock is at most that of its best part (Appendix~\ref{app:factortwo}).

\begin{locked}\begin{theorem}[The factor two]
Let a clock on a Hilbert space of finite dimension $d$ obey Eq.~\eqref{eq:lindblad}, with no Hamiltonian, jump operators of any rank grouped into any number of labels, every jump recorded, a unique steady state and a nonzero tick rate. Then $S\tres\le\tres/(\tres-\delta)\le M(d)<2$, and $M(d)$ is the largest $S\tres$ of clocks of dimension $d$ that reset to one state, attained by one of them.
\label{thm:main}
\end{theorem}\end{locked}

The largest value is attained by an actual clock because a sequence of clocks approaching $M(d)$ either converges to one or splits into groups of levels that act as clocks of lower dimension. Two levels reach $M(2)=4/3$ (Theorem~\ref{thm:d2}), and for three levels the optimal clock is known as well.

\begin{locked}\begin{theorem}[Three levels]
$M(3)=q_\star\approx1.51587$, the larger real root of
\begin{equation}
P_4(q)=270q^4-486q^3+135q^2-31q+4 .
\label{eq:P4}
\end{equation}
It is attained by an explicit three-level clock that resets to one state [Appendix~\ref{app:m3} and Fig.~\ref{fig:clock}(b)], read in the eigenbasis of its $\hat t_\star$. Every three-level clock that resets to one state with $S\tres=q_\star$ has the decay rates of that clock, up to a common scale and the order of the levels.
\label{thm:m3}
\end{theorem}\end{locked}

The value of this clock follows from linear algebra. That no three-level clock exceeds it follows from the orthogonality above, with one vector for each pair of rate ratios (Appendix~\ref{app:m3} sketches the proof).

\begin{figure}[t]
\includegraphics[width=\columnwidth]{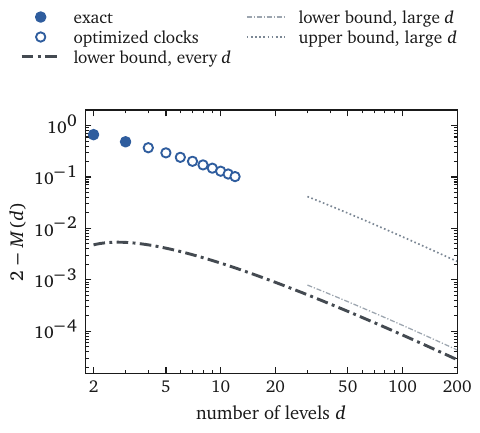} \caption{\textbf{How far the best clock stays below the factor two.} The gap $2-M(d)$ against the number of levels $d$. Filled circles, the values of Theorems~\ref{thm:d2} and~\ref{thm:m3}. Open circles, upper bounds on the gap from the optimized clocks of Appendix~\ref{app:table}. Lines, the bounds of Theorem~\ref{thm:gap}, the thick one for every $d\ge2$ and the two thin ones as $d\to\infty$, drawn from $d=30$.}
\label{fig:gap}
\end{figure}

Approaching two takes many decay rates spread over a wide range (Fig.~\ref{fig:gap}).

\begin{locked}\begin{theorem}[The gap]
For every $d\ge2$,
\begin{equation}
2-M(d)>0.0399\,\frac{(\ln d)^2}{d^2},
\label{eq:lf-thm}
\end{equation}
and
\begin{equation}
\begin{aligned}\frac6{\pi^4}&\le\liminf_{d\to\infty}\frac{d^2[2-M(d)]}{(\ln d)^2}\\&\le\limsup_{d\to\infty}\frac{d^2[2-M(d)]}{(\ln d)^2}\le\frac{32}{\pi^2}.\end{aligned}
\label{eq:lf-thm-asym}
\end{equation}
Hence $2-M(d)=\Theta[(\ln d)^2/d^2]$, that is, it lies between two constant multiples of $(\ln d)^2/d^2$ for every large $d$.
\label{thm:gap}
\end{theorem}\end{locked}

Clocks whose rates form a geometric progression come this close to two (Appendix~\ref{app:gap}). To come closer, the survival probability of the wait would have to follow the power law $1/t^2$ more closely, and over more decades of time, than a sum of $d$ decaying exponentials can. Inverting the gap, a clock short of two by a margin $\varepsilon$ needs of order $\varepsilon^{-1/2}\ln(1/\varepsilon)$ levels. Twelve levels give $M(12)\ge1.8981$.

\section{Reading the order of the ticks}
\label{sec:order}

A record also holds the order of its labels, which carries timing information once the record has memory~\cite{zheng2026kinetic}. Counting patterns, such as pairs of successive labels, still leaves $M(d)$ as the cap. A finite automaton that reads the labels in order is a classical register, and the clock and the automaton together form a Hamiltonian-free clock with the decay rates of the original one. Whenever the two have a unique joint steady state, the best estimator linear in the counts of the automaton's transitions obeys $S\tres\le M(d)$, and this covers the counts of patterns of any fixed length (Appendix~\ref{app:factortwo}).

The Fisher information of the ordered labels limits every other estimator. An observation of duration $T$ yields the record $\bm k=(N;k_1,\dots,k_N)$ of the number $N$ of ticks and their ordered labels, with probability $P_T(\bm k)$. The Fisher information of this distribution about $T$ is
\begin{equation}
\mathcal I_{\mathrm{seq}}(T)=\sum_{\bm k}\frac{[\partial_TP_T(\bm k)]^2}{P_T(\bm k)},
\label{eq:fr-Iseq}
\end{equation}
where the sum runs over records with $P_T(\bm k)>0$. Every unbiased estimator has a variance of at least $1/\mathcal I_{\mathrm{seq}}$~\cite{braunstein1994statistical}, and $T\mathcal I_{\mathrm{seq}}$ plays the role of $S$.

\begin{locked}\begin{theorem}[Every estimator of the label record]
Let a clock obey the hypotheses of Theorem~\ref{thm:main} and start in any state $\rho_0$. Then
\begin{equation}
\limsup_{T\to\infty}T\,\mathcal I_{\mathrm{seq}}(T)\,\tres\le2 .
\label{eq:fr-thm}
\end{equation}
Let $\E_T$ and $\Var_T$ denote the mean and the variance over the records at elapsed time $T$. Then every estimator $\Theta(\bm k)$ of the elapsed time that depends on the record alone, not on $T$, whose mean can be differentiated in $T$ term by term over the records, and whose slope $d\E_T[\Theta]/dT$ tends to $1$, obeys $\limsup_{T\to\infty}T/\Var_T(\Theta)\le2/\tres$.
\label{thm:fullrecord}
\end{theorem}\end{locked}

The proof (Appendix~\ref{app:fullrecord}) uses that the waits are hidden from the observer. A change of $T$ can be shared among the waits in any way that keeps their sum, and a good sharing turns the response of the record into an overlap with the vector $w$ of Sec.~\ref{sec:factor2} for every wait at once. The proof also gives the sharper bound $2\mathrm{CV}^2/(1+\mathrm{CV}^2)$ in place of $2$, where $\mathrm{CV}$ is the coefficient of variation of the wait between successive ticks in the steady state. For a Poisson clock this is one, the true value.

\section{What a value above two certifies}
\label{sec:record}

\begin{figure*}[t]
\includegraphics[width=\textwidth]{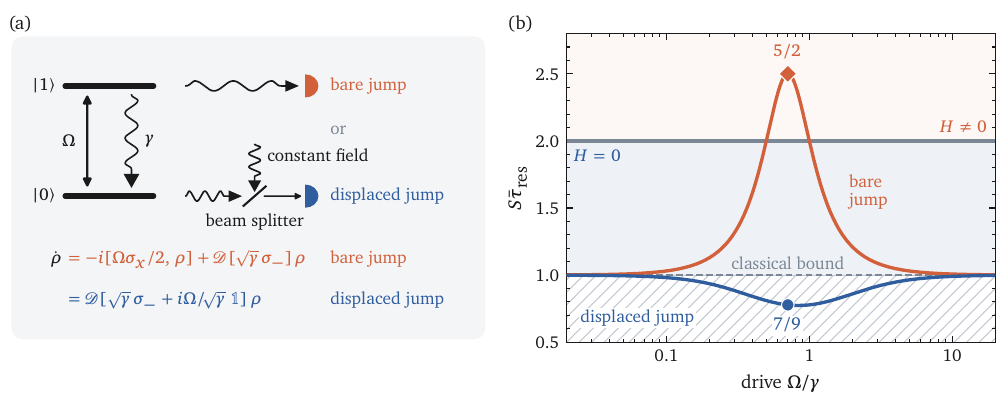} \caption{\textbf{One master equation, two clocks.} (a) The light of a driven two-level emitter is recorded directly, as the bare jump (orange), or after a constant field is added, as the displaced jump (blue). Both forms are one master equation. (b) $S\tres$ against the drive. The bare record is a clock with a Hamiltonian and peaks at $5/2$ at $\Omega=\gamma/\sqrt2$ (diamond). The displaced record is a Hamiltonian-free clock and stays below the classical bound, passing $7/9$ at this drive (circle). Shading as in Fig.~\ref{fig:clock}(b).}
\label{fig:driven}
\end{figure*}

Theorem~\ref{thm:main} turns a measured precision into a statement about the clock. If every jump is recorded and $S\tres$ exceeds two, the recorded jump operators come with a Hamiltonian, which rotates the state of the clock between one click and the next. At a known dimension $d$ any value above $M(d)$ is enough, for two levels any value above $4/3$. The certificate needs every decay channel to be monitored. A classical cascade through $d$ states with equal rates, read at its last transition~\cite{prech2025optimal}, has waits that are sums of $d$ exponential steps and reaches $S\tres=(d+1)/2$, above two for $d\ge4$. The certificate is thus meant for clocks whose decay channels are known, such as an emitter with an identified level scheme.

Whether the master equation has a Hamiltonian is another question, since one master equation can be written with several sets of jump operators. A general clock obeys
\begin{equation}
\frac{d\rho}{dt}=-i[H,\rho]+\sum_k\mathcal D[L_k]\rho ,
\label{eq:general}
\end{equation}
with the dissipator $\mathcal D[L]\rho=L\rho L^\dagger-\frac12\{L^\dagger L,\rho\}$. The detector fixes the jump operators $L_k$, and $H$ then governs the evolution between ticks. We call a record Hamiltonian-free if the jump operators it registers come with $H=0$, and a master equation Hamiltonian-free if some choice of its jump operators does. A shift by a multiple $\alpha$ of the identity~\cite{wiseman2009quantum,landi2024current} obeys
\begin{equation}
\mathcal D[L+\alpha\openone]\rho=\mathcal D[L]\rho-i\big[\tfrac i2(\alpha^\ast L-\alpha L^\dagger),\rho\big],
\label{eq:displace}
\end{equation}
and recording the displaced jump $L+\alpha\openone$ thus trades part of the dissipator for a Hamiltonian at a fixed master equation.

The driven emitter is an instance. A two-level emitter with lowering operator $\sigma_-=|0\rangle\langle1|$ decays at the rate $\gamma$ and is driven at the Rabi frequency $\Omega$ by the Hamiltonian $\Omega\sigma_x/2$. By Eq.~\eqref{eq:displace} with $\alpha=i\Omega\gamma^{-1/2}$, its master equation equals $\mathcal D[\sqrt\gamma\sigma_-+i\Omega\gamma^{-1/2}\openone]$. Recording the bare jump $\sqrt\gamma\sigma_-$ gives a clock whose state the drive rotates between ticks. Recording the displaced jump means adding a constant field to the emitted light before the detector, as a local oscillator does. The drive still acts on the emitter, but the evolution between ticks conditioned on this second record is Hamiltonian-free, and Theorem~\ref{thm:d2} holds it to $4/3$.

The bare record beats the classical bound and the displaced one stays below it (Fig.~\ref{fig:driven}). Every tick of the bare record resets the emitter to its ground state, and $S\tres=(1+\mathcal R)/2$ with the accuracy $\mathcal R$, the squared mean of the wait over its variance~\cite{erker2017autonomous}. The drive must first lift the emitter out of its ground state, which suppresses early ticks, and at $\Omega=\gamma/\sqrt2$ the clock reaches $\mathcal R=4$ and $S\tres=5/2$. The displaced record gives $7/9$ at this drive and stays below one at every drive (Appendix~\ref{app:imperfect}). Rotation can do far more. The quasi-ideal clocks of Woods et al.~\cite{woods2019autonomous} have a Hamiltonian and an accuracy that grows at least as fast as $d^{2-\zeta}$ for every fixed $\zeta>0$~\cite{woods2022quantum}, and their $S\tres$ with one label grows without bound. The two-level clock of Dost and Woods, with $\mathcal R=4$~\cite{dost2023quantum}, reaches $5/2$ as well.

The emitter is an instance of a general rule. With $L=\epsilon H$ and $\alpha=i/\epsilon$, Eq.~\eqref{eq:displace} reads
\begin{equation}
\mathcal D\big[\epsilon H+i\epsilon^{-1}\openone\big]\rho=\epsilon^2\mathcal D[H]\rho-i[H,\rho],
\label{eq:shift}
\end{equation}
and a weak decay channel $\epsilon H$, displaced by a large constant, acts as the Hamiltonian $H$. Add this channel to a clock that has the Hamiltonian $H$, a unique steady state and a finite $\tres$. The new master equation can be written free of a Hamiltonian, whereas a record of the old jumps and of $\epsilon H$ keeps it. As $\epsilon\to0$ the $S\tres$ of this record comes to at least its old value, since the steady state, the covariances and $\tres$ solve linear equations that stay regular, and the weight of the new label can be set to zero. No threshold on $S\tres$ can therefore certify a Hamiltonian in the master equation.

A Hamiltonian also wins at matched decay rates. If the rates differ by a factor of at most $K$, a Hamiltonian-free clock obeys $S\tres\le2(K^2+1)/(K+1)^2$, which tends to one for equal rates. For every $K>1$ there are two-level clocks with a Hamiltonian, as weak as desired compared with the fastest decay, that come arbitrarily close to $S\tres=(11+8\sqrt2)/7=3.188$ (Proposition~\ref{thm:matched} in Appendix~\ref{app:imperfect}). They tick many times within one relaxation time of their master equation, a resource that this comparison leaves free.

Detectors also miss ticks at random, while the missed jump still acts on the clock. If the clock resets to one state and all its detectors share one efficiency, the threshold stays at $M(d)$ however low the efficiency is (Proposition~\ref{prop:efficiency}). Unequal efficiencies can lift a clock past $M(d)$. A classical cycle through two states with unit rates, whose transitions are read with the efficiencies $1$ and $\eta$, has $S=1$ and a mean residual time of $\frac12[1+(2-\eta)]$, and its $S\tres=(3-\eta)/2$ exceeds $M(2)=4/3$ for $\eta<\frac13$. A real reset, finally, is a pulse of finite duration $\tau_p$, during which a Hamiltonian acts. If the pulse empties the level $|0\rangle$, it raises the cap by a factor of at most $e^{\gamma_{\max}\tau_p}$, with $\gamma_{\max}$ the largest decay rate (Appendix~\ref{app:imperfect}).

\section{Discussion}
\label{sec:discussion}

Two resources set how far a clock can beat the classical bound. Interference between decay paths needs no Hamiltonian and gains at most a factor of two, because the state only decays between ticks. Rotation of the state between ticks can go beyond it. A value above two is therefore the signature of such a rotation, provided that no jump goes unrecorded. Theorem~\ref{thm:qcur} adds to the kinetic~\cite{garrahan2017simple,diterlizzi2019kinetic} and thermodynamic~\cite{barato2015thermodynamic,gingrich2016dissipation} uncertainty relations a bound whose quantum correction $\delta$ is nonzero at $H=0$, where the correction of Prech et al.~\cite{prech2025role} vanishes. One master equation can have many precisions (Figs.~\ref{fig:theta} and~\ref{fig:driven}), and a correction that is tight in every record must depend on how the light is recorded.

The bounds set the price of a Hamiltonian-free clock. Two levels with decay rates in the ratio $3+2\sqrt2$ save a quarter of the averaging time of a Poisson clock with equal $\tres$, and many levels save almost half of it. Coming within a margin $\varepsilon$ of two takes of order $\varepsilon^{-1/2}\ln(1/\varepsilon)$ levels (Theorem~\ref{thm:gap}) and decay rates that differ by a factor of at least about $4/\varepsilon$ [Eq.~\eqref{eq:kant}]. The optimized clocks spread their rates much more widely than this minimum, by $1.7\times10^5$ at twelve levels, where $\varepsilon=0.10$.

The cleanest test is the dependence of $S\tres$ on the detection angle (Fig.~\ref{fig:theta}). Turning the polarizer leaves the master equation and $\tres$ unchanged, and Eq.~\eqref{eq:D-Stheta} predicts values between $2/3$ and $4/3$. Candidates are emitters whose decay paths can be recombined at a detector. A charged quantum dot decays to a coherent combination of two spin states~\cite{dutt2005stimulated}, and an ion in a cavity emits horizontally and vertically polarized photons degenerate within the cavity linewidth~\cite{krutyanskiy2019light}. In the ion, two excited sublevels would emit into the two polarization modes at rates in the ratio $3+2\sqrt2$, with a Zeeman splitting well below the decay rates, and a Raman pulse much faster than the decay and phase-locked to the polarizer would reset the ion.

The main obstacle to a violation is detection efficiency. Two equal detectors need more than $2/3$ for the optimal two-level clock (Appendix~\ref{app:imperfect}). A quantum-dot source reaches an end-to-end efficiency of $0.5652(7)$~\cite{ding2025highefficiency}, an ion in a cavity read at both outputs of a polarizing beam splitter detects $0.462(3)$ of its photons~\cite{schupp2021interface}, and an atom in a cavity $0.4318(7)$~\cite{thomas2022efficient}. All three fall short of $2/3$, the first by $0.10$. The dependence on the angle has no threshold, and at the efficiency of the quantum-dot source $S\tres$ would still run from $0.73$ to $0.95$.

Two questions remain open. One is the constant of the gap to two, which Theorem~\ref{thm:gap} leaves between two bounds. The other is whether an estimator that reads the order of the ticks can exceed $M(d)$, the most that counting them allows with $d$ levels. Over long observations it cannot exceed two (Theorem~\ref{thm:fullrecord}). An estimator above $M(d)$ would show that the order holds timing information that no weighted count reveals.

\section*{Data and code availability}

The data and code that support the findings of this study are available from the corresponding author upon reasonable request.

\section*{Acknowledgments}

The author gratefully acknowledges the Department of Physics, Indian Institute of Technology Delhi, for computational resources and support.

\section*{Author contributions}
Rohit Narula is the sole author of this work and is responsible for all of its content.

\appendix

\section{The clock uncertainty relation and the two-level value}
\label{app:relation}

This appendix proves Theorems~\ref{thm:qcur} and~\ref{thm:d2}. Appendix~\ref{app:factortwo} derives Theorem~\ref{thm:main} from Theorem~\ref{thm:qcur}. Appendices~\ref{app:m3}, \ref{app:gap}, \ref{app:fullrecord} and~\ref{app:imperfect} rest on these results and can be read in any order. The hypotheses of Theorem~\ref{thm:qcur} hold throughout unless stated otherwise. The index $k$ runs over jump operators, each with the weight of its label, which changes neither $\bm w\cdot\bm J$ nor $\bm w^{\top}\mathsf D\bm w$.

\subsection{The uncertainty relation}

\begin{proof}[Proof of Theorem~\ref{thm:qcur}]
The no-jump part of the generator $\cL$ is $\cL_0(\rho)=-\frac12\{\Gamma,\rho\}$. A vector in the kernel of $\Gamma$ would be a steady state without ticks, hence $\Gamma>0$ and
\begin{equation}
(-\cL_0)^{-1}(X)=\int_0^\infty e^{-\Gamma t/2}Xe^{-\Gamma t/2}dt .
\label{eq:A-inverse}
\end{equation}
Stationarity equates the average post-jump state with
\begin{equation}
\rho_{\mathrm{pj}}=\sum_kL_k\rho_{\mathrm{ss}}L_k^\dagger=\tfrac12\{\Gamma,\rho_{\mathrm{ss}}\}\ge0 ,
\label{eq:A-sigma}
\end{equation}
which has trace $\mathcal A$.

\emph{The covariance is a squared norm.} Let the Hermitian $X_w$ solve the Poisson equation $-\cL^\dagger(X_w)=\Gamma_w-(\bm w\cdot\bm J)\openone$ with $\Gamma_w=\sum_kw_kL_k^\dagger L_k$ and $\tr(X_w\rho_{\mathrm{ss}})=0$, and let $A_k=w_kL_k+[X_w,L_k]$. The known covariance rates of counts~\cite{landi2024current} read
\begin{equation}
\bm w^{\top}\mathsf D\bm w=\sum_kw_k^2J_k+2\sum_kw_k\tr\big[X_wL_k\rho_{\mathrm{ss}}L_k^\dagger\big] .
\label{eq:A-wDw}
\end{equation}
Expanding $\sum_k\tr(A_k^\dagger A_k\rho_{\mathrm{ss}})$ gives this right side and two further terms. They cancel by the Poisson equation and the identity
\begin{equation}
\sum_k[X,L_k]^\dagger[X,L_k]=\cL^\dagger(X^2)-X\cL^\dagger(X)-\cL^\dagger(X)X
\label{eq:A-cdc}
\end{equation}
for Hermitian $X$. With $H=0$ and every jump recorded, $\sum_kL_k^\dagger X_wL_k=\cL^\dagger(X_w)+\frac12\{\Gamma,X_w\}$. Hence
\begin{equation}
\begin{gathered}
\bm w^{\top}\mathsf D\bm w=\sum_k\tr(A_k^\dagger A_k\rho_{\mathrm{ss}}),\\
\sum_kL_k^\dagger A_k=(\bm w\cdot\bm J)\openone+\tfrac12[X_w,\Gamma].
\end{gathered}
\label{eq:A-cov}
\end{equation}

\emph{Cauchy--Schwarz.} Write $\rho=\rho_{\mathrm{ss}}$ and let $Y$ be Hermitian and supported on the range of $\rho$. In the semi-inner product $\langle U,V\rangle=\sum_k\tr(U_k^\dagger V_k\rho)$ the operators $U_k=L_kY\rho^+$ have squared norm $\tr(\rho^+Y\Gamma Y)$ and, by Eq.~\eqref{eq:A-cov}, the overlap $(\bm w\cdot\bm J)\tr Y+\frac12\tr(Y[X_w,\Gamma])$ with the $A_k$. The last trace is imaginary. Cauchy--Schwarz for the real part, optimized over the scale of $Y$ and then over $Y$, gives
\begin{equation}
(\bm w\cdot\bm J)^2\,\Phi_\Gamma(\rho)\le\bm w^{\top}\mathsf D\bm w
\label{eq:A-cs}
\end{equation}
for every $\bm w$, with $\Phi_\Gamma$ of Eq.~\eqref{eq:phi}. The trial operator $Y=\rho/\mathcal A$ gives $\Phi_\Gamma(\rho)\ge1/\mathcal A>0$. Maximizing over $\bm w$ yields $S\le1/\Phi_\Gamma(\rho)\le\mathcal A$.

\emph{The functional is a distance.} Expanding the Frobenius norm gives
\begin{equation}
\begin{aligned}
&\big\|\Gamma^{1/2}Y(\rho^+)^{1/2}-\Gamma^{-1/2}\rho^{1/2}\big\|_2^2\\
&\qquad=\tres-\big[2\tr Y-\tr(\rho^+Y\Gamma Y)\big],
\end{aligned}
\label{eq:A-distance}
\end{equation}
and $\Phi_\Gamma(\rho)=\tres-\delta$ with $\delta\ge0$. The distance vanishes for some $Y$ if and only if $Y=\Gamma^{-1}\rho$, and this operator is Hermitian if and only if $[\Gamma,\rho]=0$.
\end{proof}

\subsection{Clocks that reset to one state}

The waits and labels of successive ticks are independent and identically distributed. An estimate that adds $f(k)$ per tick, scaled to $\E[f]=\E[t]$, has a variance that grows at the rate $\E[(f-t)^2]/\E[t]$~\cite{cox1966statistical}, which is least for $f(k)=\E[t|k]$. A random instant falls in a wait with probability proportional to its length, and on average halfway through it. Hence $\tres=\E[t^2]/(2\E[t])$, and Eq.~\eqref{eq:reduced} follows.

\subsection{Two levels}

\begin{proof}[Proof of Theorem~\ref{thm:d2}]
For two levels and $\rho_{\mathrm{ss}}$ of full rank, the maximizer in Eq.~\eqref{eq:phi} solves
\begin{equation}
Y\Gamma\rho_{\mathrm{ss}}+\rho_{\mathrm{ss}}\Gamma Y=2\rho_{\mathrm{ss}}^2 .
\label{eq:A-stat}
\end{equation}
Solving this linear $2\times2$ problem gives $\Phi_\Gamma(\rho_{\mathrm{ss}})=\tr Y=\tres-\delta$ with the $\delta$ of Eq.~\eqref{eq:delta2}. A steady state of rank one is an eigenstate of $\Gamma$ by Eq.~\eqref{eq:A-sigma}, and then $\delta=0$.

\emph{The bound.} In the eigenbasis of $\Gamma$ the state $\rho_{\mathrm{pj}}$ has the diagonal entries $\gamma_jp_j$ and the off-diagonal entry $\frac12(\gamma_1+\gamma_2)\rho_{12}$. Its positivity gives
\begin{equation}
|\rho_{12}|^2\le\frac{4\gamma_1\gamma_2p_1p_2}{(\gamma_1+\gamma_2)^2} .
\label{eq:A-cap}
\end{equation}
With $z=p_1p_2\le\frac14$ and $s=(\gamma_1-\gamma_2)/(\gamma_1+\gamma_2)$, inserting this cap in Eq.~\eqref{eq:delta2} gives
\begin{equation}
\begin{aligned}
\frac14-\frac{\delta}{\tres}&\ge\frac14-\frac{4zs^2(1-s^2)}{1-(1-4z)s^2}\\
&=\frac{(1-4z)(1-s^2)+4z(1-2s^2)^2}{4[1-(1-4z)s^2]}\ge0 ,
\end{aligned}
\label{eq:A-quarter}
\end{equation}
and Theorem~\ref{thm:qcur} yields $S\tres\le\tres/(\tres-\delta)\le\frac43$.

\emph{Equality.} If $S\tres=\frac43$, both terms of the last numerator vanish and the cap is attained. Then $p_1=p_2$ and $s^2=\frac12$, which is the rate ratio $3-2\sqrt2$ up to relabelling, and $\rho_{\mathrm{pj}}=\mathcal A|e\rangle\langle e|$ has rank one. The cap is $|\rho_{12}|^2=\frac18<p_1p_2$, which makes $\rho_{\mathrm{ss}}$ full rank, and Eq.~\eqref{eq:A-sigma} forces the range of every $L_k$ into the span of $|e\rangle$. The clock resets to $|e\rangle$. Its populations are proportional to $x_j/\gamma_j$ and are equal for $x_1=\gamma_1/(\gamma_1+\gamma_2)=(2+\sqrt2)/4$.

\emph{The value is attained.} Take this clock with $\gamma_1=1$ and two labels, where the first row of the detection basis is $(\cos\theta,e^{i\varphi}\sin\theta)$. The mean conditional variance is $\Var t-C^2/(P_1P_2)$, with $P_k$ the label probabilities and $C$ the covariance of $t$ with the indicator of the first label. Integrating the density $p_1(t)$ of Eq.~\eqref{eq:pk} and $t\,p_1(t)$ gives
\begin{equation}
\begin{gathered}
P_1=\tfrac12+\tfrac14(\sqrt2\cos2\theta+\sin2\theta\cos\varphi),\\
C=-\tfrac14(1+\sqrt2)\cos2\theta,\\
\tfrac23\Var t=\tfrac12\E[t^2]=3+2\sqrt2 ,
\end{gathered}
\label{eq:A-moments}
\end{equation}
and Eq.~\eqref{eq:reduced} becomes Eq.~\eqref{eq:D-Stheta}. With $c=\cos2\theta$ and $b=\sin2\theta\cos\varphi$, the fraction in Eq.~\eqref{eq:D-Stheta} is at most $\frac34$ if and only if $10c^2+6\sqrt2\,cb+3b^2\le12$. This quadratic form has the eigenvalues $12$ and $1$, and $c^2+b^2\le1$. Equality holds at $(c,b)=\pm(3,\sqrt2)/\sqrt{11}$, the real basis at $\theta_\star$ up to the order of the labels.
\end{proof}

\section{The factor two}
\label{app:factortwo}

\subsection{Estimates and vectors orthogonal to them}

\emph{The least error.} For a detection basis with conditional means $\mu_k=\E[t|k]$ set $\hat t=\sum_k\mu_k|v_k\rangle\langle v_k|$. Since $\sum_k|v_k\rangle\langle v_k|=\openone$,
\begin{equation}
\begin{aligned}
&\sum_k(t-\mu_k)^2|v_k\rangle\langle v_k|-(t-\hat t)^2\\
&\qquad=\sum_k(\mu_k-\hat t)|v_k\rangle\langle v_k|(\mu_k-\hat t)\ge0 ,
\end{aligned}
\label{eq:ft-elim}
\end{equation}
and $\E[\Var(t|k)]\ge\int_0^\infty\|(t-\hat t)u\|^2dt$. Conversely, the eigenbasis of any Hermitian $\hat t$, read with its eigenvalues as estimates, attains this integral, and conditional means do at least as well. Expanding the square gives Eq.~\eqref{eq:sld}.

\emph{Orthogonal vectors.} Let $g(0)=0$ and let $g$ grow no faster than a power of $t$. The vector $w_g=\frac12(g'-g\Gamma)u$ satisfies $2\,\mathrm{Re}\langle w_g,\hat tu\rangle=\frac{d}{dt}(g\langle u,\hat tu\rangle)$ and is orthogonal to every estimate in the inner product of Sec.~\ref{sec:factor2}. The choice $g=t^2$ is the vector $w$, and two more choices are used below.

First, let $g=2t$, for which $w_1=(1-t\Gamma)u$. Integration by parts gives $\|w\|^2=\E[t^2]$, $\langle w,w_1\rangle=\E[t]$ and $\|w_1\|^2=1$, and the overlaps $-\frac12\E[t^2]$ of $w$ and $-\E[t]$ of $w_1$ with $tu$. Projecting $tu$ on the plane of $w$ and $w_1$ bounds the error of every estimate by
\begin{equation}
\E[\Var(t|k)]\ge\frac{\E[t^2]^2}{4\Var t},\quad\text{or}\quad Q_{\max}\le2-\frac{2\E[t]^2}{\E[t^2]} .
\label{eq:F-twotest}
\end{equation}
The moments are $\E[t]=\sum_jx_j/\gamma_j$ and $\E[t^2]=2\sum_jx_j/\gamma_j^2$. If the largest rate is at most $K$ times the smallest, Kantorovich's inequality gives
\begin{equation}
Q_{\max}\le2-\frac{4K}{(K+1)^2} .
\label{eq:kant}
\end{equation}

Second, let $\bar F(t)=\sum_jx_je^{-\gamma_jt}$ be the survival function of the wait, with $-\bar F'=\|u\|^2$, and let $g'=\bar F/(-\bar F')$, which is bounded. By parts, $w_g$ has squared norm $I/4$ and overlap $-I/2$ with $tu$, where $I$ is the integral on the right of
\begin{equation}
\int_0^\infty\big\|(t-\hat t)u\big\|^2dt\ge\int_0^\infty\frac{\bar F^2}{-\bar F'}\,dt .
\label{eq:gap-surv}
\end{equation}

\subsection{General clocks}

\begin{proof}[Proof of Theorem~\ref{thm:main}]
The steady state of a clock that resets to $|e\rangle$ is proportional to
\begin{equation}
R=\int_0^\infty e^{-\Gamma t/2}|e\rangle\langle e|e^{-\Gamma t/2}dt,
\label{eq:ft-R}
\end{equation}
the solution of $\frac12\{\Gamma,R\}=|e\rangle\langle e|$.

\emph{Step 1: one reset state.} We show that
\begin{equation}
\Phi_\Gamma(R)=\tr(\Gamma^{-1}R)/Q_{\max}(\Gamma,e) .
\label{eq:ft-comp}
\end{equation}
Theorem~\ref{thm:qcur} in the best detection basis gives $\Phi_\Gamma(R)\le\tr(\Gamma^{-1}R)/Q_{\max}$. For the converse we turn the maximizer $Y$ of Eq.~\eqref{eq:phi} into a time operator. The range of $R$ is spanned by the projections of $|e\rangle$ on the eigenspaces of $\Gamma$. On it $\Gamma$ has distinct eigenvalues, $R$ is invertible, and in the basis of the normalized projections $|e\rangle$ has components $e_i>0$. The function maximized in Eq.~\eqref{eq:phi} is strictly concave with real coefficients, and its unique maximizer is real. Stationarity reads $\Gamma YR^{-1}+R^{-1}Y\Gamma=2\openone$, that is, $\Gamma YR^{-1}=\openone-\mathsf C$ with $\mathsf C$ real and antisymmetric. With $\xi(t)=e^{-\Gamma t/2}|e\rangle$,
\begin{equation}
\begin{aligned}\Phi_\Gamma(R)&=\tr(R^{-1}Y\Gamma Y)\\&=\int_0^\infty\big\|\Gamma^{-1/2}(\openone-\mathsf C)\xi\big\|^2dt .\end{aligned}
\label{eq:ft-phiC}
\end{equation}
There is a real symmetric $X$ with $\frac12[\Gamma,X]=\mathsf C$ and $X|e\rangle=0$. The first condition fixes its off-diagonal entries, the $\gamma_i$ being distinct, and the second its diagonal, the $e_i$ being positive. Let $\hat t=\Gamma^{-1/2}(\openone+\frac12\{\Gamma,X\})\Gamma^{-1/2}$ and $\zeta(t)=(X-t)\xi(t)$, which vanishes at $t=0$ and as $t\to\infty$. Then
\begin{equation}
\begin{aligned}
\zeta'+\tfrac12\Gamma\zeta&=-(\openone-\mathsf C)\xi,\\
\zeta'-\tfrac12\Gamma\zeta&=\Gamma^{1/2}(t-\hat t)u .
\end{aligned}
\label{eq:ft-zeta}
\end{equation}
The squared norms of $\Gamma^{-1/2}(\zeta'\pm\frac12\Gamma\zeta)$ differ by $\frac{d}{dt}\|\zeta\|^2$, whose integral vanishes. Hence $\Phi_\Gamma(R)=\int_0^\infty\|(t-\hat t)u\|^2dt\ge\E[t^2]/(2Q_{\max})$, and $\E[t^2]=2\tr(\Gamma^{-1}R)$ proves Eq.~\eqref{eq:ft-comp}. The value $Q_{\max}(\Gamma,e)$ depends on the distinct eigenvalues that $|e\rangle$ reaches and on its weights in their eigenspaces, and on nothing else.

\emph{Step 2: concavity.} If $\rho=\sum_\alpha\rho_\alpha$ with $\rho_\alpha\ge0$, then $\Phi_\Gamma(\rho)\ge\sum_\alpha\Phi_\Gamma(\rho_\alpha)$. For test operators $Y_\alpha$ of the parts let $Y=\sum_\alpha Y_\alpha$, $Z_\alpha=Y_\alpha\Gamma^{1/2}$ and $Z=Y\Gamma^{1/2}$. Expanding the squares of $(\rho_\alpha^+)^{1/2}Z_\alpha-\rho_\alpha^{1/2}\rho^+Z$ and summing gives
\begin{equation}
\sum_\alpha Z_\alpha^\dagger\rho_\alpha^+Z_\alpha\ge Z^\dagger\rho^+Z ,
\label{eq:ft-convex}
\end{equation}
whose trace is the claim.

\emph{Step 3: the split.} By Eq.~\eqref{eq:A-sigma}, $\frac12\{\Gamma,\rho_{\mathrm{ss}}\}=\sum_\alpha p_\alpha|e_\alpha\rangle\langle e_\alpha|$ with $p_\alpha>0$ and orthonormal $|e_\alpha\rangle$. The map $\rho\mapsto\frac12\{\Gamma,\rho\}$ is invertible, and therefore $\rho_{\mathrm{ss}}=\sum_\alpha p_\alpha R_\alpha$ with $R_\alpha$ the operator of Eq.~\eqref{eq:ft-R} for $|e_\alpha\rangle$. With $M(d)$ the supremum of $Q_{\max}$ in dimension $d$,
\begin{equation}
\frac1S\ge\Phi_\Gamma(\rho_{\mathrm{ss}})\ge\sum_\alpha\frac{p_\alpha\tr(\Gamma^{-1}R_\alpha)}{Q_{\max}(\Gamma,e_\alpha)}\ge\frac{\tres}{M(d)} ,
\label{eq:ft-assembly}
\end{equation}
since $\sum_\alpha p_\alpha\tr(\Gamma^{-1}R_\alpha)=\tr(\Gamma^{-1}\rho_{\mathrm{ss}})=\tres$.

\emph{Step 4: the supremum is attained,} and Eq.~\eqref{eq:sos} then gives $M(d)<2$. We use induction on $d$ from $M(1)=1$. Take clocks that reset to one state, with decay rates in descending order, largest rate one and $Q_{\max}\to M(d)$. By Step~1 a repeated rate or a zero weight lowers the dimension, and the induction hypothesis applies. Otherwise pass to a subsequence along which $\Gamma$, $|e\rangle$ and the ratios of successive rates converge. The functional
\begin{equation}
\Phi_\Gamma(\rho)=\sup_{Z=Z^\dagger}\big[2\tr(\rho Z)-\tr(Z\rho^{1/2}\Gamma\rho^{1/2}Z)\big]
\label{eq:ft-Z}
\end{equation}
is lower semicontinuous in $\Gamma$ and $\rho$ together. If all limiting rates are positive, $R$ and $\tr(\Gamma^{-1}R)$ converge, and by Eq.~\eqref{eq:ft-comp} the limiting clock attains $M(d)$. If some limiting rate is zero, the ratio $r=\gamma_{j+1}/\gamma_j$ tends to zero for some $j$. Let $R_{\mathrm f}$, $R_{\mathrm s}$ and $R_{\mathrm{fs}}$ be the blocks of $R$ on the $j$ fast levels, on the $d-j$ slow ones and between them, and let $\varsigma=\|R_{\mathrm f}^{-1/2}R_{\mathrm{fs}}R_{\mathrm s}^{-1/2}\|$. The entries of $R$ are $2e_i\bar e_l/(\gamma_i+\gamma_l)$, and Cauchy's determinant formula gives
\begin{equation}
1-\varsigma^2\ge\frac{\det R}{\det R_{\mathrm f}\det R_{\mathrm s}}\ge\Big(\frac{1-r}{1+r}\Big)^{2j(d-j)} .
\label{eq:ft-cauchy}
\end{equation}
Hence $\varsigma\to0$, while $R\ge(1-\varsigma)(R_{\mathrm f}\oplus R_{\mathrm s})$. Step~2 makes $\Phi_\Gamma$ monotone, and with Step~1 for each block
\begin{equation}
\Phi_\Gamma(R)\ge(1-\varsigma)\frac{\tr(\Gamma^{-1}R)}{M(d-1)} .
\label{eq:ft-split}
\end{equation}
In the limit $M(d)\le M(d-1)$, which is attained by the induction hypothesis.
\end{proof}

\subsection{Patterns of labels}

Let an automaton with finitely many states $s$ move from $s$ to $\kappa(s,k)$ at each tick of label $k$. The clock and the automaton together are a Hamiltonian-free clock with the jump operators $L_k\otimes|\kappa(s,k)\rangle\langle s|$, the labels $(s,k)$ and the decay operator $\Gamma\otimes\openone$. A unique joint steady state is block diagonal in $s$, its partial trace is $\rho_{\mathrm{ss}}$, and its residual time is $\tres$. The eigenvectors of its average post-jump state can be taken of the form $|e\rangle\otimes|s\rangle$, and Step~1 gives $Q_{\max}(\Gamma\otimes\openone,e\otimes s)=Q_{\max}(\Gamma,e)\le M(d)$. Equation~\eqref{eq:ft-assembly} then bounds every estimator linear in the counts of the labels $(s,k)$ by $S\tres\le M(d)$. Patterns of $m$ labels are counted by the automaton that holds the last $m-1$ of them. It forgets its first state after $m-1$ ticks, which makes the joint steady state unique.

\section{Three levels}
\label{app:m3}

We show in full that the clock of Theorem~\ref{thm:m3} reaches $q_\star$ and sketch the proof that every other three-level clock stays at or below it. By Theorem~\ref{thm:main} it is enough to consider clocks that reset to one state.

\begin{proof}[Sketch of the proof of Theorem~\ref{thm:m3}]
\emph{The clock.} It is fixed by four numbers, the values at $q=q_\star$ of
\begin{equation}
\begin{aligned}
e_1&=\tfrac1{42}(-270q^3+486q^2-75q+47),\\
e_2&=\tfrac2{567}(-7830q^3+12744q^2-1485q+566),\\
e_3&=\tfrac1{567}(67770q^3-109296q^2+13473q-5288),\\
q_1&=\tfrac1{42}(5850q^3-9480q^2+1205q-456).
\end{aligned}
\label{eq:C-field}
\end{equation}
Its rates are the three roots of $\chi(\zeta)=\zeta^3-e_1\zeta^2+e_2\zeta-e_3$, which are distinct and positive, and its reset weights are $x_j=(\gamma_j^2+q_1\gamma_j+e_3)/\chi'(\gamma_j)$, which are positive and sum to one. In units of the largest, the rates are $1$, $0.2107$ and $0.04536$, with the weights $0.8052$, $0.1747$ and $0.0201$. The operators $A$ and $B$ of Sec.~\ref{sec:factor2} solve $\Gamma A+A\Gamma=2u(0)u(0)^\dagger$ and $\Gamma B+B\Gamma=2A$. In the basis $\Gamma^{-2}u(0)$, $\Gamma^{-1}u(0)$, $u(0)$ these equations and the one for $\hat t_\star$ are linear systems with coefficients rational in $q_\star$, and solving them gives
\begin{equation}
\E[t^2]=2q_\star\big[\E[t^2]-\tr(\hat t_\star B)\big] ,
\label{eq:C-root}
\end{equation}
where $P_4(q_\star)=0$ is used. By Eq.~\eqref{eq:qmax} the clock has $Q_{\max}=q_\star$.

\emph{Sketch of the upper bound.} A clock with a repeated rate or a zero weight acts as a clock of at most two levels, which Theorem~\ref{thm:d2} covers. If the largest and the smallest rate differ by a factor of at most $16/3$, Eq.~\eqref{eq:kant} gives $Q_{\max}<1.47$. For the other clocks every vector orthogonal to all estimates bounds the error from below, and the best such vector solves a dual problem with one multiplier for each pair of levels. A choice of multipliers proves $Q_{\max}\le q_\star$ for all reset weights at once if it makes three explicit functions of the two ratios of successive rates nonpositive. Near the clock of Eq.~\eqref{eq:C-field} the multipliers are tangent to the optimal ones, and elsewhere they are simple functions of one ratio. Monotonicity, concavity and tangent bounds then reduce the proof to $131$ comparisons between explicit numbers, the closest of which holds with a margin of $4.4\times10^{-5}$. The inequalities are strict away from the optimal rate ratios, which makes the optimal rates unique.
\end{proof}

\section{The order of the gap to two}
\label{app:gap}

\begin{proof}[Outline of the proof of Theorem~\ref{thm:gap}]
We outline the proof. By Theorem~\ref{thm:main} it is enough to bound $Q_{\max}$ for clocks that reset to one state.

\emph{No clock comes closer.} Choose the unit of time with $\E[t^2]=2$ and use the logarithm of time $v=\ln t$. Let $\Upsilon(v)=t^2\bar F(t)$ and $\Xi(v)=-t^3\bar F'(t)$, for which $\int\Upsilon\,dv=1$, $\int\Xi\,dv=2$ and $\Upsilon'=2\Upsilon-\Xi$. Equation~\eqref{eq:gap-surv} becomes
\begin{equation}
2-Q_{\max}\ge\frac{8\mathcal N}{1+4\mathcal N},\qquad\mathcal N=\frac18\int\frac{\Upsilon'^2}{\Xi}\,dv .
\label{eq:gap-Ns}
\end{equation}
A small $\mathcal N$ makes $\Upsilon$ small and flat. Cauchy--Schwarz with the weight $\Xi$, and $\sup\Xi\le\frac{27}{4e}\sup\Upsilon$, give the first two of the bounds
\begin{equation}
\begin{gathered}
\sup\Upsilon\le2\,\mathcal N^{1/2},\qquad\int\Upsilon'^2dv\le\frac{108}e\,\mathcal N^{3/2},\\
\int\Upsilon^2dv\le\frac2{\sqrt3}\,\mathcal N^{1/2} .
\end{gathered}
\label{eq:gap-three}
\end{equation}
For the third let $P(v)$ be the integral of $\Xi$ up to $v$, which grows from $0$ to $2$. Since $\int\Upsilon\Upsilon'dv=0$, $2\int\Upsilon^2dv=\int\Upsilon\,\Xi\,dv=-\int\Upsilon'(P-1)\,dv$, and Cauchy--Schwarz applies with $\int\Xi(P-1)^2dv=\frac23$.

On the other hand, $\Upsilon(v)=\sum_jW_j\phi(v+\ln\gamma_j)$ is a sum of $d$ translates of the one function $\phi(v)=e^{2v}e^{-e^v}$, with weights $W_j=x_j/\gamma_j^2$ that sum to one, and such a sum cannot be flat. Plancherel's theorem turns the integrals in Eq.~\eqref{eq:gap-three} into integrals of $|\sum_jW_j\gamma_j^{i\omega}|^2$ over the frequency $\omega$. The Fourier transform of $\phi$ has $|\hat\phi(\omega)|^2=(1+\omega^2)\pi\omega/\sinh\pi\omega$. For $\Lambda\ge1$ and $\beta^2=\min[\frac13,\pi\Lambda^3(1+\Lambda^2)/\sinh\pi\Lambda]$ it obeys $|\hat\phi|^2(1+\omega^2/\beta^2)\ge1-|\omega|/\Lambda$ on $|\omega|\le\Lambda$. Extended by zero, the right side is a triangle, whose transform, a Fej\'er kernel, is nonnegative, and keeping the diagonal terms with $\sum_jW_j^2\ge1/d$ gives
\begin{equation}
\frac2{\sqrt3}\,\mathcal N^{1/2}+\frac{108}{e\beta^2}\,\mathcal N^{3/2}\ge\frac\Lambda{2\pi d} .
\label{eq:gap-master}
\end{equation}
At $\Lambda=(2/\pi)\ln d$ the first term dominates for large $d$, and $\mathcal N\ge[3/(4\pi^4)+o(1)](\ln d)^2/d^2$, which is the constant $6/\pi^4$. For every $d\ge5$, $\mathcal N\le\frac1{200}(\ln d)^2/d^2$ contradicts Eq.~\eqref{eq:gap-master}. Divided by $(\ln d)/d$, its left side is then largest at $d=5$, where it is $0.0860$, below $1/\pi^2$ on the right. This gives the constant $0.0399$. For $d\le4$ the first bound of Eq.~\eqref{eq:gap-three} is enough. Some $W_j$ is at least $1/d$ and $\sup\phi=4e^{-2}$, which gives for every $d$ a bound that is the stronger one up to $d=46$,
\begin{equation}
2-M(d)\ge\frac{32e^{-4}}{d^2+16e^{-4}} .
\label{eq:gap-small}
\end{equation}

\emph{Geometric clocks come this close.} For a continuum of rates and a flat envelope, the last integral of Eq.~\eqref{eq:sos} vanishes for the operator $\hat t=e^{-y/2}(1-\partial_y^2)e^{-y/2}$ in the variable $y=\ln\gamma$. Take the $d$ rates $\gamma_j=e^{j\lambda}$ and the reset weights $x_j\propto\gamma_j^2\sin^2(j\vartheta)$ with $\vartheta=\pi/(d+1)$, a sine envelope that vanishes at both ends of the grid of rates. On this grid finite differences replace $-\lambda^2\partial_y^2$, whose Fourier symbol is $X^2$, by the first $n$ terms $\mathsf s_n(X)$ of the series
\begin{equation}
X^2=\sum_{m\ge1}\frac{2\cdot4^m}{m^2\binom{2m}m}\sin^{2m}\frac X2,\qquad|X|\le\pi,
\label{eq:gap-series}
\end{equation}
and $\hat t$ becomes a band matrix of half-width $n$. Away from the ends of the grid, the $j$th component of the remainder $(3t/2-t^2\Gamma/4-\hat t)u$ is, as a function of $\tau=\gamma_jt$, a sum of $(\frac32\tau-\frac14\tau^2-1)e^{-\tau/2}$ and of the dilated exponentials $e^{k\lambda}e^{-e^{k\lambda}\tau/2}$ with $|k|\le n$, weighted by the finite differences and by the envelope at $j+k$. The Mellin transform $\int_0^\infty\tau^{iz}(\cdot)\,d\tau$ with $z=\omega+\frac i2$ maps the first to $\mathsf g(\omega)z^2$ and the others to $\mathsf g(\omega)e^{-ik\lambda z}$, where $|\mathsf g|^2=2\pi/\cosh\pi\omega$. The dilations have become phases. The finite differences add them up to $\mathsf s_n(\lambda z\pm\vartheta)/\lambda^2$, one sign for each exponential in the sine envelope. Both signs contribute equally, and their cross terms cancel in the sum over the grid, up to a term from its ends. Plancherel's theorem then gives
\begin{equation}
\begin{gathered}
2-M(d)\le4\big(I^{1/2}+I_{\mathrm e}^{1/2}\big)^2,\\
I=\int_{-\infty}^\infty\Big|z^2-\frac{\mathsf s_n(\lambda z+\vartheta)}{\lambda^2}\Big|^2\frac{d\omega}{\cosh\pi\omega},
\end{gathered}
\label{eq:gap-mellin}
\end{equation}
where $I_{\mathrm e}$ comes from the ends of the grid. Take $n$ a large enough multiple of $\ln d$ and $\lambda=(1-\varepsilon)\pi^2/[(2+\varepsilon)\ln d]$ with a small $\varepsilon>0$. Four contributions remain.
\begin{itemize}
\item \emph{The envelope.} With $X^2$ in place of $\mathsf s_n(X)$ the integrand is $|2\vartheta z/\lambda+\vartheta^2/\lambda^2|^2$, and its integral is $2\vartheta^2/\lambda^2+\vartheta^4/\lambda^4$.
\item \emph{Frequencies $|\omega|\le(1-\varepsilon)\pi/\lambda$.} The series converges geometrically, the terms left out sum to $O(d^{-2})$, and they add $O[(\ln d)^4/d^4]$ to $I$.
\item \emph{Higher frequencies.} Since $n\lambda^2\to0$ the bracket is of order $\omega^2+\lambda^{-2}$, and the weight is at most $2e^{-\pi|\omega|}$, which has fallen to $2d^{-2-\varepsilon}$ where they start. They add $O[(\ln d)^4/d^{2+\varepsilon}]$. This term sets the largest admissible $\lambda$.
\item \emph{The ends.} At most $2n$ rates have neighbours missing from the grid, where the envelope is at most $n\vartheta$. This gives $I_{\mathrm e}=O[(\ln d)^7/d^3]$.
\end{itemize}
The last three are smaller than $\vartheta^2/\lambda^2$, which is of order $(\ln d)^2/d^2$. Hence $2-M(d)\le[8+o(1)]\,\vartheta^2/\lambda^2$, and $\varepsilon\to0$ gives the constant $32/\pi^2$.
\end{proof}

\section{Fisher information of the label record}
\label{app:fullrecord}

This appendix proves Theorem~\ref{thm:fullrecord} and the sharper bound of Sec.~\ref{sec:order}.

\begin{proof}[Proof of Theorem~\ref{thm:fullrecord}]
\emph{The response of a record.} Let $t_1,\dots,t_N$ be the waits of a record $\bm k$ and $t_{N+1}$ the time from its last tick to $T$. They fill the simplex of nonnegative $t_i$ with sum $T$. For an initial state $\rho_0=\sum_\alpha p_\alpha|\psi_\alpha\rangle\langle\psi_\alpha|$ the amplitude
\begin{equation}
\begin{aligned}
\Psi={}&\sqrt{p_\alpha}\,e^{-\Gamma t_{N+1}/2}L_{k_N,m_N}e^{-\Gamma t_N/2}\\
&\cdots L_{k_1,m_1}e^{-\Gamma t_1/2}|\psi_\alpha\rangle ,
\end{aligned}
\label{eq:fr-Psi}
\end{equation}
where $m$ numbers the jump operators of a label, gives $P_T(\bm k)$ as the integral of $\|\Psi\|^2$ over the simplex, summed over $\alpha$ and the $m_i$. We write $\langle\cdot\rangle_T$ for this integral and sum, taken over all records as well. Let $\Gamma^{(i)}\Psi$ be $\Psi$ with $\Gamma$ inserted next to $e^{-\Gamma t_i/2}$, let $\Sigma_2=\sum_it_i^2$, and let
\begin{equation}
\begin{aligned}
W_1&=\sum_{i=1}^{N+1}\Big(\frac12-\frac{t_i}2\Gamma^{(i)}\Big)\Psi,\\
W_0&=\sum_{i=1}^{N+1}\Big(t_i-\frac{t_i^2}2\Gamma^{(i)}\Big)\Psi .
\end{aligned}
\label{eq:st-W}
\end{equation}
Rescaling the simplex shows that $\partial_TP_T(\bm k)$ is the integral of $\sum_i\partial_{t_i}(\xi_i\|\Psi\|^2)$ for the field $\xi_i=t_i/T$, where $T=\sum_jt_j$ is differentiated as well. The field $t_i^2-t_i\Sigma_2/T$ sums to zero over $i$ and vanishes on the faces $t_i=0$, and its divergence integrates to zero. Evaluating both divergences gives, for every real $\mu$, $\partial_TP_T(\bm k)$ as the integral of $2\,\mathrm{Re}\langle\Psi,Z^{\mathrm D}+\mu Z^\tau/T\rangle$ with
\begin{equation}
\begin{aligned}
Z^{\mathrm D}&=\frac{W_1-\frac12\Psi}T,\\
Z^\tau&=W_0-\frac{\Sigma_2}T\Big(W_1+\frac12\Psi\Big).
\end{aligned}
\label{eq:st-Z}
\end{equation}
By Cauchy--Schwarz, $\mathcal I_{\mathrm{seq}}(T)\le4\langle\|Z^{\mathrm D}+\mu Z^\tau/T\|^2\rangle_T$.

\emph{Sums over the waits.} Expanding the square gives sums over one, two or more waits with polynomials in $t_i$ and $\Gamma$ inserted at them. A Laplace transform in $T$ turns each sum into a product. With $\mathcal J(X)=\sum_{k,m}L_{k,m}XL_{k,m}^\dagger$ and $\mathcal K(s)X=\int_0^\infty e^{-sa}\mathcal J(e^{-\Gamma a/2}Xe^{-\Gamma a/2})da$, the waits between insertions give factors $\mathcal G=(1-\mathcal K)^{-1}$, and each insertion gives a factor $\mathcal K$ with the inserted polynomial under the integral. A unique steady state attracts every initial state~\cite{nigro2019uniqueness}, and $\mathcal G$ has therefore no pole with $\mathrm{Re}\,s\ge0$ other than the simple one at $s=0$, with residue $\rho_{\mathrm{pj}}\tr(\cdot)$. Each inserted wait thus brings a factor $\mathcal AT$ times the average of the insertion over a wait that starts in $\rho_{\mathrm{pj}}/\mathcal A$, up to lower orders in $T$. An insertion whose average vanishes for every starting state cancels one pole and lowers the order in $T$ by one.

The polynomials $\frac12-\frac t2\Gamma$ and $t-\frac{t^2}2\Gamma$, inserted on one side of the state, are of this last kind, since $\int_0^\infty\gamma(\frac12-\frac{\gamma t}2)e^{-\gamma t}dt=\int_0^\infty\gamma(t-\frac{\gamma t^2}2)e^{-\gamma t}dt=0$. Pairs of different waits therefore contribute $O(1)$ to $T^2\langle\|\cdot\|^2\rangle_T$. Inserted on both sides at one wait, the two polynomials and their product have the averages $\frac14$, $\E^0[t^2]$ and $\frac12\E^0[t]$, where $\E^0[t]=1/\mathcal A$ and $\E^0[t^2]=2\tres/\mathcal A$ are the moments of the wait after a tick in the steady state. The scalar $t_i^2$ in $\Sigma_2$ has the average $\E^0[t^2]$. Collecting terms,
\begin{equation}
\begin{aligned}
&T^2\big\langle\|Z^{\mathrm D}+\mu Z^\tau/T\|^2\big\rangle_T\\
&\quad=T\Big(\frac{\mathcal A}4+\mu-\mu\mathcal A\tres+\mu^2\mathcal A\tres^2\Big)+O(1),
\end{aligned}
\label{eq:st-growth}
\end{equation}
and with $x=2\mu\tres$
\begin{equation}
\limsup_{T\to\infty}T\,\mathcal I_{\mathrm{seq}}(T)\,\tres\le\mathcal A\tres(1-x)^2+2x .
\label{eq:st-x}
\end{equation}
At $x=1$ this is Eq.~\eqref{eq:fr-thm}. The best choice $x=1-1/(\mathcal A\tres)$ gives $2-1/(\mathcal A\tres)=2\mathrm{CV}^2/(1+\mathrm{CV}^2)$, since $\mathrm{CV}^2=2\mathcal A\tres-1$.

\emph{Estimators.} A record changes through its last tick and its last wait. With $\rho_{\bm k}$ the part of the state at time $T$ that carries the record $\bm k$, and $\bm k'$ the record without its last tick, $\partial_TP_T(\bm k)=\tr\mathcal J_{k_N}(\rho_{\bm k'})-\tr(\Gamma\rho_{\bm k})$, where $\mathcal J_k$ collects the jumps of label $k$. Hence $\sum_{\bm k}|\partial_TP_T(\bm k)|\le2\gamma_{\max}$ with $\gamma_{\max}$ the largest eigenvalue of $\Gamma$, and $\sum_{\bm k}P_T(\bm k)=1$ can be differentiated term by term, as $\E_T[\Theta]$ can by hypothesis. Then $d\E_T[\Theta]/dT=\sum_{\bm k}(\Theta-\E_T[\Theta])\,\partial_TP_T(\bm k)$, and Cauchy--Schwarz gives the Cram\'er--Rao bound $(d\E_T[\Theta]/dT)^2\le\Var_T(\Theta)\,\mathcal I_{\mathrm{seq}}(T)$. The slope tends to one, which proves the theorem.
\end{proof}

\section{Emitters, missed ticks and reset pulses}
\label{app:imperfect}

\subsection{The two records of the driven emitter}

\emph{The bare jump.} Every tick returns the emitter to $|0\rangle$, and Eq.~\eqref{eq:reduced} for one label reads $S\tres=\E[t^2]/(2\Var t)=(1+\mathcal R)/2$ with $\mathcal R=\E[t]^2/\Var t$. Integrating the no-jump evolution gives
\begin{equation}
\E[t]=\frac2\gamma+\frac\gamma{\Omega^2},\qquad\E[t^2]=\frac8{\gamma^2}+\frac2{\Omega^2}+\frac{2\gamma^2}{\Omega^4}
\label{eq:F-moments}
\end{equation}
and
\begin{equation}
S\tres=\frac52-\frac{3(\gamma^2-2\Omega^2)^2}{2(\gamma^4-2\gamma^2\Omega^2+4\Omega^4)} .
\label{eq:F-bare}
\end{equation}

\emph{The displaced jump.} Set $\gamma=1$, $b=1+2\Omega^2$ and $L=\sigma_-+i\Omega\openone$. The average post-jump state is maximally mixed,
\begin{equation}
L\rho_{\mathrm{ss}}L^\dagger=\frac J2\openone,\qquad J=\frac{2\Omega^4}b ,
\label{eq:F-post}
\end{equation}
and $\tres=\tr[(L^\dagger L)^{-1}\rho_{\mathrm{ss}}]=(b-J)/\Omega^4$. For one label Eq.~\eqref{eq:A-wDw} is
\begin{equation}
\mathsf D=J+2\tr\big[X\,L\rho_{\mathrm{ss}}L^\dagger\big]=J(1+\tr X),
\label{eq:F-one}
\end{equation}
where $-\cL^\dagger(X)=L^\dagger L-J\openone$ and $\tr(X\rho_{\mathrm{ss}})=0$. The adjoint Bloch equations give $\tr X=(1+8\Omega^2)/b^2$. Restoring $\gamma$,
\begin{equation}
S\tres=\frac{J\tres}{1+\tr X}=1-\frac{2\gamma^2\Omega^2}{\gamma^4+6\gamma^2\Omega^2+2\Omega^4} .
\label{eq:F-displaced}
\end{equation}

\subsection{Matched decay rates}

Let $K$ bound the ratio of the largest to the smallest decay rate, $\gamma_{\max}\le K\gamma_{\min}$, and let $M(d;K)$ be the supremum of $S\tres$ over the clocks of Theorem~\ref{thm:main} that obey this bound. The strength $h=(E_{\max}-E_{\min})/(2\gamma_{\max})$ of a Hamiltonian compares the spread of its eigenvalues with the fastest decay.

\begin{locked}\begin{proposition}[Matched resources]
(i) Every clock of Theorem~\ref{thm:main} with $\gamma_{\max}\le K\gamma_{\min}$ obeys
\begin{equation}
S\tres\le M(d;K)\le\frac{2(K^2+1)}{(K+1)^2},
\label{eq:mr-cap}
\end{equation}
in every dimension $d$. In two levels $M(2;K)=(K+1)^4/(K^4+14K^2+1)$ for $1\le K\le3+2\sqrt2$, and $M(2;K)=4/3$ for larger $K$. (ii) For every $K>1$ and every $h_0>0$ there are two-level clocks with one jump operator, every jump recorded, a unique steady state, $\gamma_{\max}\le K\gamma_{\min}$ and a Hamiltonian of strength $h\le h_0$ whose $S\tres$ is arbitrarily close to $(11+8\sqrt2)/7=3.188$.
\label{thm:matched}
\end{proposition}\end{locked}

\begin{proof}
(i) The clocks that reset to one state in Eq.~\eqref{eq:ft-assembly} have the decay operator $\Gamma$ of the whole clock, and Eq.~\eqref{eq:kant} bounds them all. In two levels let $g$ be the ratio of the rates and $\varrho=4g/(g+1)^2$. Equations~\eqref{eq:delta2} and~\eqref{eq:A-cap} with $p_1p_2\le\frac14$ give $\delta/\tres\le\varrho(1-\varrho)$, and Theorem~\ref{thm:qcur} gives $S\tres\le1/(1-\varrho+\varrho^2)$. A spread of at most $K$ means $\varrho\ge4K/(K+1)^2$. The bound is largest at equality for $K\le3+2\sqrt2$ and at $\varrho=\frac12$ beyond. A clock that resets to one state, with reset weights in the ratio of its rates, has $p_1=p_2$ and a post-jump state of rank one, which makes every step an equality in its best detection basis.

(ii) For $0<r<1$ and $c>0$ let $\tilde L=\sigma_--r\sigma_-^\dagger$, and record the jump $L=c\openone+\tilde L$ with the Hamiltonian $\frac{ic}2(\tilde L^\dagger-\tilde L)$. By Eq.~\eqref{eq:displace} the master equation is $\cL=\mathcal D[\tilde L]$ for every $c$. It damps $\sigma_x$ at the rate $\frac12(1+r)^2$ and has one steady state, with populations in the ratio $1:r^2$ on $|0\rangle$ and $|1\rangle$. For large $c$, $\Gamma=c^2\openone+O(c)$ while the Hamiltonian is of order $c$, and both $K-1$ and $h$ can be made as small as desired. Moreover $J=c^2+O(1)$ and $\tres=c^{-2}[1+O(1/c)]$. In Eq.~\eqref{eq:A-wDw}, for one label of weight one, the operator $X_w$ is $2c(1-r)(1+r)^{-2}\sigma_x+O(1)$, and
\begin{equation}
S\tres\to\frac{(1+r^2)(1+r)^2}{(3r-1)^2+r^2(3-r)^2}=\frac{s(s+2)}{s^2-6s+16}
\label{eq:F-limit}
\end{equation}
with $s=r+1/r$. The derivative in $s$ has the sign of $4+4s-s^2$. The limit is largest at $s=2+2\sqrt2$, where it is $(11+8\sqrt2)/7$.
\end{proof}

\subsection{Missed ticks and dark counts}

\begin{locked}\begin{proposition}[Missed ticks and dark counts]
Let a clock of dimension $d$ obey Eq.~\eqref{eq:lindblad} with no Hamiltonian, a unique steady state and a nonzero tick rate, and let it reset to one state. Let every jump be detected with one probability $\eta>0$, independently of all other jumps, and let a missed jump still act on the clock. Let the detectors add dark counts, independent stationary Poisson clicks that do not act on the clock. With $q=1-\eta$ and $Q_\nu=\min\{M(d),2-\nu\}$, the $S$ and $\tres$ of all recorded clicks, detected ticks and dark counts together, obey
\begin{equation}
\begin{aligned}S\tres&\le C_{\mathrm{ren}}(\eta,d)\\&=\max_{\nu\in[0,1]}\frac{\eta+q\nu}{\eta^2/Q_\nu+2\eta q+q^2\nu}\le M(d) .\end{aligned}
\label{eq:eff-ren}
\end{equation}
\label{prop:efficiency}
\end{proposition}\end{locked}

\begin{proof}[Proof of Proposition~\ref{prop:efficiency}]
Let $T$ be a wait of the clock with every jump detected, $Q_1$ its $S\tres$ and $\nu=2\E[T]^2/\E[T^2]$. Theorem~\ref{thm:main} and Eq.~\eqref{eq:F-twotest} give $Q_1\le Q_\nu$, and $\nu\le1$ since $T$ is a mixture of exponentials. Every jump resets the clock, detected or missed. A detected wait $t$ is thus a sum of $n$ cycles with $P(n)=\eta q^{n-1}$, and its label is that of the last cycle. Its moments are
\begin{equation}
\begin{aligned}
\E[t^2]&=\frac{\E[T^2]}{\eta^2}(\eta+q\nu),\\
\E[\Var(t|k)]&=\frac{\E[T^2]}{\eta^2}\Big(\frac{\eta^2}{2Q_1}+\eta q+\frac{q^2\nu}2\Big),
\end{aligned}
\label{eq:H-moments}
\end{equation}
and without dark counts the detected ticks have the precision $S_\eta$ and the residual time $\tres^{(\eta)}$ with, by Eq.~\eqref{eq:reduced},
\begin{equation}
Q_\eta=S_\eta\tres^{(\eta)}=\frac{\eta+q\nu}{\eta^2/Q_1+2\eta q+q^2\nu} .
\label{eq:H-Qeta}
\end{equation}
This increases with $Q_1$, and $Q_\eta\le C_{\mathrm{ren}}(\eta,d)$ follows. Moreover, $C_{\mathrm{ren}}\ge1$ by its value at $\nu=1$. The numerator of $Q_1-Q_\eta$ is
\begin{equation}
q\big[\eta(2Q_1-1)+\nu(qQ_1-1)\big] .
\label{eq:H-mono}
\end{equation}
The bracket is linear in $\nu$. It equals $\eta(2Q_1-1)$ at $\nu=0$ and $(2Q_1-1)(Q_1-1)/Q_1$ at $\nu=2-1/Q_1$, and for $Q_1\ge1$ it is nonnegative between them. At $Q_1=Q_\nu$ both $Q_1\ge1$ and $\nu\le2-1/Q_1$ hold, hence $C_{\mathrm{ren}}\le M(d)$.

Let $r_{\mathrm d}$ be the total rate of dark counts. Rates and covariances of independent counts add, and $\bm x^{\top}A^+\bm x$ is jointly convex and homogeneous of degree one, hence subadditive. Dark counts thus add at most $r_{\mathrm d}$ to the precision, $S\le S_\eta+r_{\mathrm d}$. A detected wait is still a mixture of exponentials. If $f(s)$ is the Laplace transform of the density of $T$, that of $t$ is $\eta f/[1-qf]$. On the real axis $f$ decreases between consecutive poles $-\gamma_j$, and the poles of $\eta f/(1-qf)$ interlace them, with positive residues. The residual time of the detected ticks then has the survival function $\sum_iw_ie^{-\sigma_it}$ with $w_i>0$ and $\sum_iw_i=1$. A dark count can end it at the rate $r_{\mathrm d}$, and by concavity
\begin{equation}
\tres=\sum_i\frac{w_i}{\sigma_i+r_{\mathrm d}}\le\frac{\tres^{(\eta)}}{1+r_{\mathrm d}\tres^{(\eta)}} .
\label{eq:H-dark}
\end{equation}
Together these give $S\tres\le\max\{Q_\eta,1\}\le C_{\mathrm{ren}}$.

Equation~\eqref{eq:H-Qeta} also gives the threshold of the two-level clock when both labels are detected with the efficiency $\eta$. It exceeds one if and only if $\eta(2-\nu-1/Q_1)>1-\nu$. The optimal clock has $\nu=\frac12$ and $Q_1=\frac43$ and needs $\eta>\frac23$. Turning the polarizer varies $Q_1$ from $\frac23$ to $\frac43$ at fixed $\nu$, and at $\eta=0.565$ $Q_\eta$ runs from $0.73$ to $0.95$. Such a clock with $Q_1\le1$ never exceeds one.
\end{proof}

\subsection{Reset of finite duration}

Let a clock have $d$ decaying levels, and let every jump take it to $|0\rangle$ and be detected, without dark counts, and let each tick start one and the same pulse, a Hamiltonian that acts for the time $\tau_p$ while the levels decay and that empties $|0\rangle$. Equation~\eqref{eq:reduced} applies. The probability $s(t)$ that a wait exceeds $t$ falls at most at the rate $\gamma_{\max}$. If no tick has occurred by $\tau_p$, the clock is then in a pure state $|\psi\rangle$ of the decaying levels and is Hamiltonian-free from then on. Let $\mu\ge1/\gamma_{\max}$ and $m$ be the first two moments of the remaining wait and $\nu=2\mu^2/m\le1$. Bounding the early ticks by the decay of $s$, and the error by that of the late waits, gives
\begin{equation}
\begin{gathered}
\E[t^2]\le s(\tau_p)\,m\big[1+\nu(e^{\gamma_{\max}\tau_p}-1)\big],\\
\E[\Var(t|k)]\ge s(\tau_p)\,\frac m{2M(d)},
\end{gathered}
\label{eq:H-t2}
\end{equation}
and hence $S\tres\le M(d)\,e^{\gamma_{\max}\tau_p}$.

\section{Optimized clocks}
\label{app:table}

The open circles of Figs.~\ref{fig:clock}(b) and~\ref{fig:gap} are clocks that reset to one state, with decay rates and reset weights optimized numerically. For each of them the linear equation $A\hat t+\hat tA=2B$ gives $Q_{\max}$ from Eq.~\eqref{eq:qmax}, which the clock attains in the eigenbasis of $\hat t_\star$. For $d=4$ to $12$ this yields the lower bounds $1.6290$, $1.7048$, $1.7584$, $1.7980$, $1.8281$, $1.8516$, $1.8703$, $1.8855$ and $1.8981$ on $M(d)$, rounded down. The rates are close to a geometric progression. At twelve levels each is $0.24$ to $0.38$ times the one before, so that the rates span a factor of $1.7\times10^5$, and the weights fall faster, each $0.06$ to $0.25$ times the one before.

\bibliographystyle{quantum}
\bibliography{refs}

\end{document}